\documentclass[preprint,12pt]{elsarticle}

\usepackage{graphicx}%
\usepackage{amsmath,amssymb,amsfonts}%
\usepackage{booktabs}%
\newcommand{\vect}[1]{\mathbf{#1}}%

\journal{Current Applied Physics}

\begin{document}

\begin{frontmatter}

\title{Spectrum Analysis of Real-Time TDDFT Time-Series Data Using Dynamic Mode Decomposition}

\author[hosei]{Naoki Tani}
\author[hosei]{Satoru S. Kano}
\author[hosei]{Yasunari Zempo\corref{cor1}}
\ead{zempo@hosei.ac.jp}
\cortext[cor1]{Corresponding author}

\affiliation[hosei]{organization={Computer and Information Sciences, Hosei University},
            addressline={3-7-2 Kajino},
            city={Koganei},
            postcode={184-8584},
            state={Tokyo},
            country={Japan}}

\begin{abstract}
Real-time time-dependent density functional theory (RT-TDDFT) is widely used to predict optical spectra, but the frequency resolution of the Fourier transform (FT) of the dipole response is limited by the propagation time $T$, so that long propagations are needed to resolve narrow or closely spaced peaks. Extending our previous short report, we analyze the dipole response by dynamic mode decomposition (DMD) applied to a delay-embedded trajectory matrix with truncated singular value decomposition, which yields the excitation energies as continuous parameters that are not restricted to the FT frequency grid $2\pi/T$. For ethylene and four acenes, DMD applied to 5000-step trajectories reproduces the band-edge peak positions of FT spectra obtained from 20000-step trajectories, as well as the ordering of their intensities; for ethylene, the band-edge peak is obtained even from 1000 steps. For isolated peaks, the FT of the same short data also locates the peak approximately; the gain of DMD lies in the sharp, side-lobe-free assignment of individual modes. For fluorene oligomers up to the octamer, DMD with a small rank resolves the increasing number of closely spaced band-edge peaks at the positions of the FT peaks obtained from the same time series. An operation-count estimate indicates that, for the systems in which the shorter data suffice, the number of propagation steps, which dominates the cost, is reduced by a factor of four.
\end{abstract}


\end{frontmatter}

\section{Introduction}\label{sec:intro}

Time-dependent density functional theory (TDDFT) is a standard method for providing a first-principles description of electronic excited states and is widely used for the theoretical prediction of optical absorption cross sections and emission spectra. In particular, real-time TDDFT (RT-TDDFT), which directly solves for time evolution in real time and real space, is well suited for nonlinear responses and parallel computing of large-scale systems, playing a crucial role in materials design and the evaluation of photofunctional materials. On the other hand, the high-precision reproduction of optical spectra based on RT-TDDFT is closely linked to the length of the time-evolution data.

Spectral calculations using RT-TDDFT generally consist of two main steps. The first is the process of numerically obtaining the time evolution of the system following excitation by an external field (time propagation); here, the choice of time integration scheme, time step size, and the treatment of the real-space grid and pseudopotentials determine the accuracy and stability of the results. The second is the process of converting the obtained time series (e.g., the time dependence of the dipole moment) into the frequency domain to obtain the absorption spectrum; typically, the Fourier transform (FT) and an appropriate window function are used. However, the frequency resolution obtainable from finite-time data is inversely proportional to the time duration $T$ and is generally limited to the scale $\Delta\omega \approx 2\pi/T$, so long-time propagation is required to resolve the low-energy side (near the band edge) and narrow excitation peaks.

The following issues arise from limited-duration data: spectral leakage (side lobes caused by the finite observation window), insufficient frequency resolution, and amplification of noise and numerical errors. These issues can be mitigated by extending the propagation, but the cost increases in proportion to the propagation time, resulting in a trade-off between computational resources and spectral resolution. Therefore, numerical analysis methods are needed to efficiently extract high-resolution spectral information from short-duration data.

Several approaches have been proposed to obtain spectra from short RT-TDDFT propagations. Andrade et al.\ applied compressed sensing to the real-time simulation of atomic and molecular systems~\cite{andrade2012}, and Bruner et al.\ combined a transition-dipole decomposition with Pad\'{e} approximants to the Fourier transform~\cite{bruner2016}. In signal processing, the estimation of the frequencies and damping factors of a sum of damped sinusoids from a Hankel (trajectory) matrix is an established problem; the matrix pencil method is a representative example, and its noise sensitivity has been analyzed in terms of the Cram\'{e}r--Rao bound~\cite{hua1990}. DMD~\cite{tu2014,brunton2022}, which identifies a linear propagator from snapshot data, has also been used to extrapolate real-time electron dynamics computed with nonequilibrium Green's functions~\cite{reeves2023}. For a scalar time series embedded in a trajectory matrix, the DMD procedure used in this work belongs to the same family as these Hankel-matrix-based harmonic-retrieval methods.

Within our group, the maximum entropy method (MEM)~\cite{toogoshi2014,toogoshi2015,toogoshi2017} and singular spectrum analysis (SSA)~\cite{tani2025arxiv,tani2024jccj} have been applied to RT-TDDFT time series. MEM is based on the autocorrelation and incorporates the concept of information entropy~\cite{burg1968,haykin1979}. While MEM can yield sharp spectra from short signals, it is sensitive to the choice of model order, and stable comparison can be difficult when many closely spaced peaks coexist. SSA, which uses singular value decomposition (SVD) of the trajectory matrix to extract the principal components of the data~\cite{danilov1997}, is effective for extracting dominant components and suppressing noise; however, when the observation time is short, separating closely spaced oscillation modes is not always easy. In a short report~\cite{tani2025jccj}, we then introduced DMD with SVD truncation for the dipole response of RT-TDDFT and showed, for ethylene, benzene, naphthalene, anthracene, and tetracene, that clearer spectra than those from FT are obtained from short time series.

The present paper extends that report. The aim is to estimate band-edge peak positions and to separate closely spaced peaks under the constraint of finite propagation time, by combining SVD-based noise reduction with DMD-based mode analysis of short RT-TDDFT time series. SVD is effective for extracting the principal components of a data matrix and removing minor components, and is compatible with time-series decomposition methods such as SSA. DMD identifies a linear mapping (an approximate Koopman operator) for the observed data and directly estimates the oscillation frequencies of the dominant modes from its eigenvalues. The excitation energies are thereby obtained as continuous parameters that are not restricted to the FT frequency grid $2\pi/T$. In principle, DMD also gives decay rates and allows the time evolution to be extrapolated; these features are not used in the present analysis.

Compared with the short report~\cite{tani2025jccj}, the new contributions of this paper are as follows: (i) the spectrum obtained from the DMD modes, the computational conditions, and the DMD parameters are defined explicitly, and the DMD results are compared systematically with FT spectra obtained from the same data and from four-times-longer propagation, including the effect of the FT frequency grid; (ii) the method is applied to fluorene oligomers up to the octamer, in which the number of closely spaced band-edge peaks increases with the oligomer length; (iii) the relation between the band-edge DMD mode and the amount of data is examined down to 1000 steps; and (iv) the computational cost is estimated from operation counts.

The organization of this paper is as follows. Section~\ref{sec:methods} describes the RT-TDDFT procedure, the computational details, the FT-based analysis, and the DMD-based analysis, including the definition of the DMD spectrum. Section~\ref{sec:results} presents numerical results for ethylene, four acenes, and fluorene oligomers, examines the amount of data required, and estimates the computational cost, comparing the results with FT-based spectral analysis. Section~\ref{sec:conclusion} gives the conclusions and outlines future prospects.

\section{Methods}\label{sec:methods}

In this section, we describe the DMD-based analysis of time-series data obtained from TDDFT. Optical response calculations using RT-TDDFT consist of two steps: numerically obtaining the time evolution of the system after excitation by an external field, and transforming the resulting time-series data into the frequency domain to obtain the spectrum~\cite{yabana1996,zempo2008}. We first describe the RT-TDDFT procedure and the computational details, and then explain the conventional FT-based spectral analysis and the DMD-based analysis.

\subsection{Time-dependent density-functional theory}\label{subsec:tddft}

This section outlines the procedure of real-time TDDFT calculations. The ground-state total energy in density functional theory (DFT) with the local density approximation is derived from the Kohn--Sham (KS) equations. DFT alone is insufficient to accurately describe optical responses and absorption spectra involving electronic excited states; this limitation was resolved by Runge and Gross, who introduced the time-dependent extension of the DFT equations~\cite{runge1984}. The equation of motion of TDDFT combined with pseudopotentials can be written as
\begin{equation}
\begin{gathered}
i\frac{\partial}{\partial t}\psi_{j}(\mathbf{r},t) = H\psi_{j}(\mathbf{r},t), \\
H = -\frac{1}{2}\nabla^{2} + V_{\mathrm{ion}}^{\mathrm{ps}}(\mathbf{r}) + V_{\mathrm{H}}(\mathbf{r},t) + V_{\mathrm{XC}}\left[\rho(\mathbf{r},t)\right] + V_{\mathrm{ext}}(\mathbf{r},t)
\end{gathered}
\label{eq:tdks}
\end{equation}
where $\psi_{j}$ denotes the $j$th wave function. The Hamiltonian $H$ is the KS Hamiltonian $H_{\mathrm{KS}}$ with the perturbation $V_{\mathrm{ext}}(\mathbf{r},t)$ added, i.e., $H=H_{\mathrm{KS}}+V_{\mathrm{ext}}(\mathbf{r},t)$. $V_{\mathrm{ion}}^{\mathrm{ps}}(\mathbf{r})$ is the ionic pseudopotential, $V_{\mathrm{H}}$ is the Hartree potential, and $V_{\mathrm{XC}}$ is the exchange-correlation potential. The Hartree and exchange-correlation potentials are expressed through the electron charge density $\rho(\mathbf{r},t)=\sum_{j} \left| \psi_{j}(\mathbf{r},t) \right|^{2}$, where the sum runs over all occupied states $j$, and the Hartree potential is determined by $\nabla^{2}V_{\mathrm{H}}=-4\pi \rho$. Equation~(\ref{eq:tdks}) is written in atomic units. In the analysis below, energies are given in eV and times in units of $\hbar/\mathrm{eV}$ ($\hbar=1$).

Prior to the optical response calculation, the electronic structure is first optimized using conventional DFT to determine the stationary state. Next, the external potential $V_{\mathrm{ext}}$ is applied to the system as a perturbation, and the linear response of the system is followed in real time. In this work, a real-time, real-space approach was adopted to solve Eq.~(\ref{eq:tdks}) using the finite-difference method. This approach has the advantage of being well suited to parallel computing.

The external potential is applied as a perturbation of the form $V_{\mathrm{ext}}(\mathbf{r},t)=-\mathbf{E}(t)\cdot \mathbf{r}$. The dipole moment is $\mu_{\xi}(t)=\sum_{j}\left\langle \psi_{j}(t) \middle| \xi \middle| \psi_{j}(t) \right\rangle$, where $\xi$ denotes $x$, $y$, or $z$. When a pulsed electric field of the form $E(t)=k\delta(t)$ is applied in the $\xi$ direction at $t=0$, the polarizability $\alpha_{\xi}(\omega)$ can be obtained directly from the FT of the dipole moment $\mu_{\xi}(t)$~\cite{yabana1996}:
\begin{equation}
\alpha_{\xi}(\omega) = \frac{1}{k}\int \mu_{\xi}(t)\, e^{i\omega t}\,dt
\label{eq:alpha}
\end{equation}
where $k$ is the strength of the external perturbation in the $\xi$ direction. Furthermore, using the imaginary part of the polarizability, the total oscillator strength $S(\omega)$ is calculated as the spectrum:
\begin{equation}
S(\omega) = \frac{2\omega}{\pi}\,\mathrm{Im}\,\alpha(\omega)
\label{eq:S}
\end{equation}
where $\alpha =(\alpha_{x}+\alpha_{y}+\alpha_{z})/3$ is the mean polarizability.

The time-dependent wave function $\psi_{j}(\mathbf{r},t)$ is expressed as
\begin{equation}
\psi_{j}(\mathbf{r},t) = e^{-iHt}\psi_{j}(\mathbf{r},0).
\label{eq:propagator}
\end{equation}
The initial wave function $\tilde{\psi}_{j}$ for the above perturbation in the $\xi$ direction at $t=0$ is obtained from
\begin{equation}
\left.\tilde{\psi}_{j}\right|_{t=0} = \exp\left[ -i\int_{-0}^{+0} \left( H_{\mathrm{KS}}-k\,\delta(t)\,\xi \right)dt \right] \psi_{j}(\mathbf{r},0),
\label{eq:kick}
\end{equation}
which reduces to the very simple form
\begin{equation}
\left.\tilde{\psi}_{j}\right|_{t=0} = e^{ik\xi}\psi_{j}(\mathbf{r},0).
\label{eq:kick2}
\end{equation}

\subsection{Computational details}\label{subsec:details}

All RT-TDDFT calculations were performed with our own real-space finite-difference code on a uniform grid with a spacing of 0.3~\AA{}, using the local density approximation with the Ceperley--Alder exchange-correlation energy~\cite{ceperley1980,perdew1981} and norm-conserving Troullier--Martins pseudopotentials~\cite{troullier1991}. Each molecule was placed at the center of a rectangular simulation box, whose size was chosen for each system so that the vacuum region between the outermost atoms and the box boundary was at least 3.5~\AA{} wide in every direction. The wave functions were set to zero outside the box. The molecular structures were optimized within the LDA. The time-evolution operator in Eq.~(\ref{eq:propagator}) was evaluated for each time step by a fourth-order Taylor expansion. The delta kick of strength $k=0.01$ (atomic units) was applied separately in the $x$, $y$, and $z$ directions, where the $x$ axis was taken along the long molecular axis, i.e., the C$=$C bond of ethylene and the direction in which the benzene rings are arranged in the acenes and fluorene oligomers. The time series $\mu(t)$ shown in the figures are the $x$ components, because this direction most clearly reflects the differences among the molecules. DMD and FT were applied to the dipole response for each kick direction, and the oscillator strengths were averaged over the three directions according to Eq.~(\ref{eq:S}). The dipole moment $\mu(t)$ was recorded at every time step $\Delta t=0.002~\hbar/\mathrm{eV}$ (about 1.3~as) for all systems, and the time series $F=\left[ \mu(t_{i}) \right]_{i=1}^{N}$ at discrete times $t_{i}=i\Delta t$ up to the total propagation time $T=N\Delta t$ was analyzed. For example, $N=5000$ and $20000$ correspond to $T=10$ and $40~\hbar/\mathrm{eV}$ (about 6.6 and 26~fs), respectively. The DMD parameters are summarized in Table~\ref{tab:params}; their definitions are given in Section~\ref{subsec:dmd}.

\begin{table}[tb]
\caption{Data length and DMD parameters. $N$: number of time steps ($\Delta t=0.002~\hbar/\mathrm{eV}$); $T=N\Delta t$; $r$: rank of the truncated SVD; ratio: cumulative contribution ratio of the squared singular values (Section~\ref{subsec:dmd}). The window length is $\tau=N/2$ in all cases. For the acenes, $r$ was chosen for each molecule so that the cumulative contribution ratio reached 90\%. For ethylene with $N=1000$, the same rank as for $N=5000$ was used.}
\label{tab:params}
\begin{tabular}{@{}lrrrr@{}}
\toprule
System & $N$ & $T$ ($\hbar/\mathrm{eV}$) & $r$ & Ratio \\
\midrule
Ethylene & 5000 & 10 & 19 & 98\% \\
Ethylene (Fig.~\ref{fig:dmd_modes}(b,d)) & 1000 & 2 & 19 & -- \\
Acenes (4 molecules) & 5000 & 10 & -- & 90\% \\
Fluorene monomer & 20000 & 40 & 5 & 90\% \\
Fluorene dimer & 20000 & 40 & 6 & 99\% \\
Fluorene tetramer & 20000 & 40 & 10 & 99\% \\
Fluorene octamer & 30000 & 60 & 15 & 99\% \\
\bottomrule
\end{tabular}
\end{table}

\subsection{Fourier transform}\label{subsec:ft}

As shown in Eq.~(\ref{eq:alpha}), the polarizability $\alpha_{\xi}(\omega)$ was obtained from the Fourier transform of the dipole moment after applying a pulsed electric field $E(t)=k\delta(t)$ in the $\xi$ direction at $t=0$. We use
\begin{equation}
\alpha_{\xi}(\omega) = \frac{1}{k}\int_{0}^{T} w(t)\left[ \mu_{\xi}(t)-\mu_{\xi}(0) \right] e^{i\omega t}\,dt
\label{eq:alpha_w}
\end{equation}
where $k$ is the kick strength and $w(t)$ is a window function introduced to minimize the effects of truncation. We apply $w(t)=1-3(t/T)^{2}+2(t/T)^{3}$.

In this way, the polarizability $\alpha_{\xi}(\omega)$ can be obtained over the entire energy range, and the total oscillator strength $S(\omega)$ is obtained as the spectrum. Numerically, the integral in Eq.~(\ref{eq:alpha_w}) is replaced by a discrete sum over the $N$ samples. This sum can be evaluated directly at arbitrary $\omega$, i.e., on a frequency grid much finer than $2\pi/T$; we refer to this as the discrete FT. Alternatively, it can be evaluated by the fast Fourier transform (FFT), which gives values only on the grid $\omega_{m}=2\pi m/T$ when no zero padding is applied. On the common grid points, both give identical values. In either case, as noted in Section~\ref{sec:intro}, the resolving power of the FT is limited to approximately $\Delta \omega \approx 2\pi /T$.

\subsection{Dynamic mode decomposition}\label{subsec:dmd}

DMD is a method developed in fluid dynamics, particularly for analyzing complex spatiotemporal data such as turbulence~\cite{brunton2022,tu2014}. In standard DMD, using multidimensional vectors $\vect{x}_{k}$ that represent the state of the system at time $t_{k}$, the snapshot sequences at adjacent times
\begin{equation}
X_{0}=\left[ \vect{x}_{1},\vect{x}_{2},\ldots ,\vect{x}_{n-1} \right], \quad X_{1}=\left[ \vect{x}_{2},\vect{x}_{3},\ldots ,\vect{x}_{n} \right]
\label{eq:snap_general}
\end{equation}
are constructed. Each column represents the state of the system at a given time, and DMD extracts the dominant time-evolution modes inherent in the data by introducing a linear operator $A$ satisfying
\begin{equation}
X_{1}\approx AX_{0}.
\label{eq:linmap_approx}
\end{equation}

In contrast, the dipole response of RT-TDDFT considered in this study is one-dimensional scalar time-series data obtained along time,
\begin{equation}
F=(\mu_{1},\mu_{2},\ldots ,\mu_{N}),
\label{eq:series}
\end{equation}
where $\mu_{k}=\mu(t_{k})$. To apply the standard DMD framework to such a one-dimensional time series, we follow the idea of delay-coordinate embedding: we introduce a window length $\tau$ and define the vector that groups $\tau$ consecutive data points,
\begin{equation}
\vect{y}_{k}=\begin{pmatrix} \mu_{k} \\ \mu_{k+1} \\ \vdots \\ \mu_{k+\tau -1} \end{pmatrix},
\label{eq:delay}
\end{equation}
as a new snapshot. That is, a trajectory (Hankel) matrix is constructed from the sequence of vectors obtained by sliding a window along the one-dimensional time series. This makes it possible to represent, in a high-dimensional space, the multiple oscillation modes underlying the time evolution even from a single observable. The two matrices $X_{0}$ and $X_{1}$ used in this study are then
\begin{equation}
X_{0}=\left[ \vect{y}_{1},\vect{y}_{2},\ldots ,\vect{y}_{n-1} \right], \quad X_{1}=\left[ \vect{y}_{2},\vect{y}_{3},\ldots ,\vect{y}_{n} \right],
\label{eq:snap_traj}
\end{equation}
with $n=N-\tau+1$, which are trajectory matrices shifted by one step relative to each other. Thus, DMD in this study is applied not to the one-dimensional time series itself but to the sequence of embedded data lifted to a higher dimension by the window length $\tau$.

The eigen-oscillation modes are extracted by DMD as follows. The regression between these states is taken using a linear mapping matrix $A$,
\begin{equation}
X_{1}=AX_{0},
\label{eq:linmap}
\end{equation}
which can be regarded as a discrete-time state equation. To obtain $A$ directly, one can use the pseudo-inverse $X_{0}^{\dagger}$ of $X_{0}$:
\begin{equation}
A=X_{1}X_{0}^{\dagger}.
\label{eq:pinv}
\end{equation}
We use $\tau=N/2$, for which the upper bound of the rank of the trajectory matrix, $\min(\tau, n-1)$, is approximately maximized, so that the largest number of modes can be extracted from the regression. With the eigenvectors $\Phi$ and eigenvalues $\Lambda$ of $A$,
\begin{equation}
A\Phi =\Phi \Lambda,
\label{eq:eigA}
\end{equation}
the eigenmodes contained in the original data can be analyzed. For noise reduction and dimensionality reduction, a low-rank approximation by SVD is applied to $X_{0}$, giving $X_{0}\approx U_{r}\Sigma_{r}V_{r}^{*}$, where $\Sigma_{r}=\mathrm{diag}(\sigma_{1},\ldots,\sigma_{r})$ contains the $r$ largest singular values and $^{*}$ denotes the conjugate transpose. In general, the rank $r$ is selected by criteria such as the cumulative contribution ratio or information criteria (AIC/BIC); we determined the rank using the cumulative contribution ratio of the squared singular values, $\sum_{i=1}^{r}\sigma_{i}^{2}/\sum_{i}\sigma_{i}^{2}$.
Because $\mu(t)$ is real, each oscillation is represented by a pair of complex-conjugate eigenvalues, so that resolving $P$ peaks requires $r\ge 2P$; for odd $r$, at least one eigenvalue is real and corresponds to a non-oscillating component. This low-rank approximation is also expected to stabilize the subsequent regression. Since $X_{0}^{\dagger}\approx V_{r}\Sigma_{r}^{-1}U_{r}^{*}$, $A$ is reduced to the low-dimensional matrix $\tilde{A}$:
\begin{equation}
\tilde{A}=U_{r}^{*}AU_{r}=U_{r}^{*}X_{1}V_{r}\Sigma_{r}^{-1}.
\label{eq:Atilde}
\end{equation}
For this reduced matrix $\tilde{A}$, the eigenvalue problem
\begin{equation}
\tilde{A}W=W\Lambda
\label{eq:eigAtilde}
\end{equation}
is solved, where $\Lambda =\mathrm{diag}(\lambda_{1},\ldots ,\lambda_{r})$ contains the eigenvalues and $W$ the eigenvectors. The eigenmodes in the original space (DMD modes) $\Phi$, a $\tau\times r$ matrix, are recovered as
\begin{equation}
\Phi =X_{1}V_{r}\Sigma_{r}^{-1}W.
\label{eq:Phi}
\end{equation}
From Eqs.~(\ref{eq:series}) and (\ref{eq:delay}), the state snapshot at a discrete time step $k$ is approximated as
\begin{equation}
\vect{y}_{k}=\Phi \Lambda^{k-1}\vect{b}, \quad \vect{b}=\Phi^{\dagger}\vect{y}_{1}.
\label{eq:yk}
\end{equation}
Setting $\Omega =\ln \Lambda /\Delta t$, i.e., $\omega_{j}=\ln(\lambda_{j})/\Delta t$ (principal branch), the above expression can be written as a function of continuous time,
\begin{equation}
\vect{y}(t)=\Phi e^{\Omega t}\vect{b},
\label{eq:yt}
\end{equation}
where $t$ is measured from $t_{1}$ and $\vect{b}$ is the amplitude vector of the DMD modes. Writing this out for the scalar data treated here, i.e., taking the first component of Eq.~(\ref{eq:yt}), yields
\begin{equation}
\mu_{\mathrm{DMD}}(t)=\sum_{j=1}^{r} \Phi_{1j}\, b_{j}\, e^{\omega_{j}t},
\label{eq:muDMD}
\end{equation}
where $\Phi_{1j}$ is the first component of the $j$th DMD mode. Since $\mu(t)$ is real, the terms appear in complex-conjugate pairs and the sum is real. $\mathrm{Re}(\omega_{j})$ corresponds to the decay rate and $\mathrm{Im}(\omega_{j})$ to the angular frequency. The amplitude vector $\vect{b}=\Phi^{\dagger}\vect{y}_{1}$ in Eq.~(\ref{eq:yk}) depends only on the first snapshot, and the DMD modes are obtained from a rank-$r$ approximation. Therefore, when reconstructing $\mu_{\mathrm{DMD}}(t)$, the coefficients $\Phi_{1j}b_{j}$ in Eq.~(\ref{eq:muDMD}), i.e., only the first row of $\Phi$ corresponding to the scalar time series, are determined by least squares so as to fit the original data $\left[ \mu(t_{i})-\mu(0) \right]_{i=1}^{N}$, from which the initial value $\mu(0)$ is subtracted, with the excitation energies $E_{j}=\mathrm{Im}\,\omega_{j}$ fixed and the decay rates $\mathrm{Re}\,\omega_{j}$ set to zero. Since $\mu(t)$ is real, each complex-conjugate pair then reduces to $s_{j}\sin(E_{j}t)+c_{j}\cos(E_{j}t)$ with real coefficients $s_{j}$ and $c_{j}$, and the fit becomes a linear least-squares problem,
\begin{equation}
\mu(t_{i})-\mu(0)\approx\sum_{j}\left[ s_{j}\sin(E_{j}t_{i})+c_{j}\cos(E_{j}t_{i}) \right], \quad i=1,\ldots,N,
\label{eq:lsq}
\end{equation}
where the sum runs over the pairs with $E_{j}>0$.

The continuous-time form, Eq.~(\ref{eq:yt}), follows from the discrete one, Eq.~(\ref{eq:yk}), as follows. In the $r$-dimensional subspace spanned by $U_{r}$, the one-step propagator is $\tilde{A}=W\Lambda W^{-1}$. Defining the continuous-time generator $\tilde{B}=W\Omega W^{-1}$ with $\Omega=\ln\Lambda/\Delta t$, we have $\tilde{A}=e^{\tilde{B}\Delta t}$. The discrete evolution by $\tilde{A}$ therefore coincides at $t=(k-1)\Delta t$ with the solution of $d\vect{a}/dt=\tilde{B}\vect{a}$; that is, the continuous generator is $\ln\tilde{A}/\Delta t$, not $\tilde{A}$ itself. Accordingly, $\Lambda^{k-1}=e^{\Omega(k-1)\Delta t}$, and Eq.~(\ref{eq:yk}) is the value of Eq.~(\ref{eq:yt}) at $t=(k-1)\Delta t$. Each mode is thus characterized by a complex frequency $\omega_{j}$ that is a continuous variable. Unlike the FT evaluated by the FFT, whose values are restricted to the grid $\omega_{m}=2\pi m/T$, the DMD frequencies are not restricted to this grid. The sampling interval $\Delta t$ only imposes the Nyquist limit $|\mathrm{Im}\,\omega_{j}|<\pi/\Delta t$, which is about 1571~eV for $\Delta t=0.002~\hbar/\mathrm{eV}$ and lies far above the energy range studied here. It should be noted, however, that the accuracy of the estimated frequencies and the ability to separate closely spaced peaks still depend on $T$ and on the noise in the data, as known from the analysis of related harmonic-retrieval methods~\cite{hua1990}.

\subsection{Spectrum from DMD modes}\label{subsec:dmdspec}

Each complex-conjugate pair $(\omega_{j},\bar{\omega}_{j})$ with $\mathrm{Im}\,\omega_{j}>0$ represents one oscillation with excitation energy $E_{j}=\mathrm{Im}\,\omega_{j}$ (in eV, with $\hbar=1$). The DMD spectrum is displayed as a stick spectrum: at each $E_{j}$, a stick is drawn whose height is the total oscillator strength carried by that mode, i.e., the contribution of the mode to $S(\omega)$ in Eq.~(\ref{eq:S}), averaged over the three kick directions in the same way as for the FT. For an ideal impulsive kick, the linear response of each excitation is a pure sine function. Substituting the sine term $s_{j}\sin(E_{j}t)$ of Eq.~(\ref{eq:lsq}) into Eqs.~(\ref{eq:alpha}) and (\ref{eq:S}) gives a delta function at $\omega=E_{j}$ with weight
\begin{equation}
f_{j}=\frac{E_{j}s_{j}}{k},
\label{eq:stick}
\end{equation}
which is used as the stick height for each kick direction; the cosine coefficients $c_{j}$ are not used. Modes with real eigenvalues, which necessarily appear for odd $r$, give $\mathrm{Im}\,\omega_{j}=0$ or $\pi/\Delta t$ and do not contribute to the energy range shown. In the figures, the FT and DMD spectra are each normalized by their own largest peak in the range shown, unless otherwise noted.

Note that the height of an FT peak depends on its linewidth, whereas the height of a DMD stick corresponds to an integrated strength. We therefore compare the two methods mainly in terms of peak positions, and for intensities only in terms of their relative order among the peaks or molecules.

\section{Results and discussion}\label{sec:results}

We apply DMD to the dynamic dipole moments obtained from RT-TDDFT calculations and evaluate the accuracy of the resulting spectral analysis. Section~\ref{subsec:ethylene} analyzes the ethylene molecule (C$_2$H$_4$). Section~\ref{subsec:acenes} treats benzene and the larger acenes, and Section~\ref{subsec:fluorene} examines fluorene oligomers, in which the number of closely spaced band-edge peaks increases with the oligomer length. Section~\ref{subsec:datasize} examines how far the data length can be reduced, and Section~\ref{subsec:cost} estimates the computational cost. Throughout, we use the term band edge for the lowest strong (bright) absorption peak.

\subsection{Ethylene}\label{subsec:ethylene}

\begin{figure}[tb]
\centering
\includegraphics[width=\linewidth]{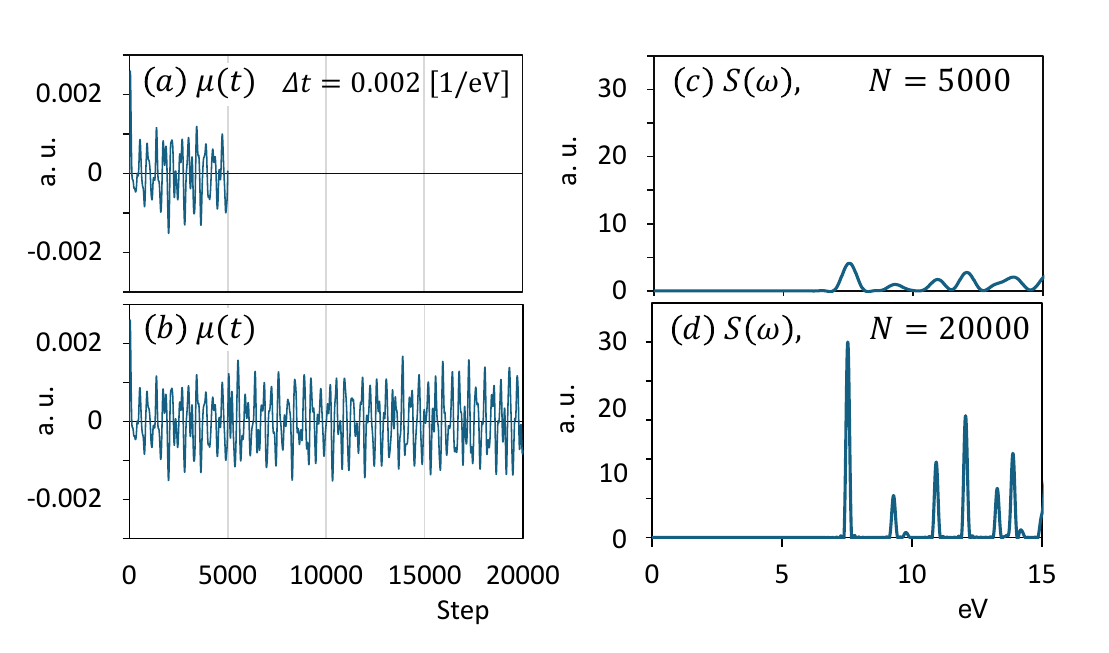}
\caption{Dipole moment $\mu(t)$ of ethylene ($x$ component) and its FT. (a) Time evolution of $\mu(t)$ up to 5000 steps; (b) time evolution of $\mu(t)$ up to 20000 steps; (c) FT of (a); (d) FT of (b).}
\label{fig:ethylene_ft}
\end{figure}

First, the method was validated using the ethylene molecule, whose electronic structure is simple and well known. The time evolution of the dipole moment was calculated with a time step of $\Delta t=0.002~\hbar/\mathrm{eV}$. The dipole moment first shows a large polarization due to the initial impulse and then begins to oscillate.

Figure~\ref{fig:ethylene_ft}(a) shows the time-series data $\mu(t)$ for $N=5000$ steps, up to $T=10~\hbar/\mathrm{eV}$, and Fig.~\ref{fig:ethylene_ft}(c) shows the spectrum obtained by applying FT to it. With such short data, the frequency spacing $2\pi/T\approx0.628$~eV is large, and the peaks are broad. In contrast, when the calculation is extended to $N=20000$ steps, $T=40~\hbar/\mathrm{eV}$ (Fig.~\ref{fig:ethylene_ft}(b)), the spacing decreases to $2\pi/T\approx0.157$~eV, and sharper peaks are obtained as shown in Fig.~\ref{fig:ethylene_ft}(d). The band-edge peak of this 20000-step FT spectrum is located at 7.51~eV, which we use as the reference value.

\begin{figure}[tb]
\centering
\includegraphics[width=\linewidth]{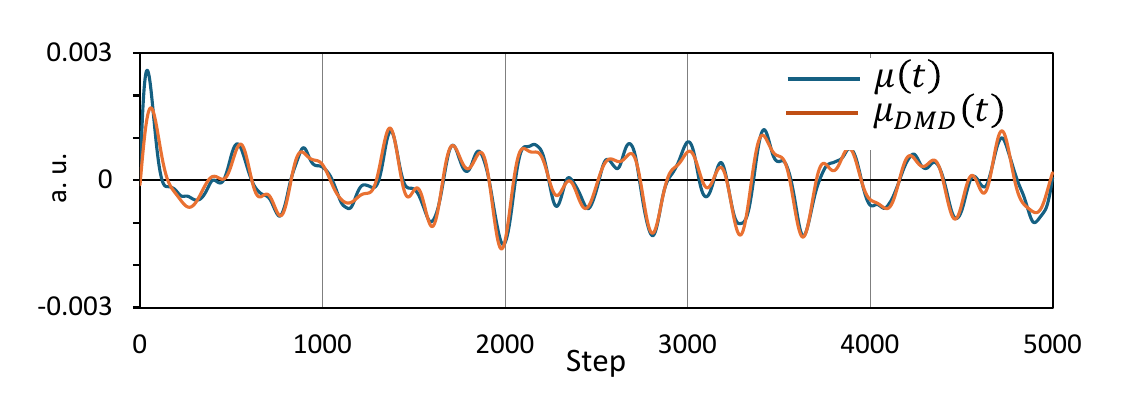}
\caption{Dynamic dipole moment $\mu(t)$ of ethylene ($x$ component, blue) and $\mu_{\mathrm{DMD}}(t)$ obtained by least-squares fitting of the sum of DMD modes (orange).}
\label{fig:ethylene_fit}
\end{figure}

DMD analysis was performed using the data with $N=5000$ steps. The DMD modes were obtained by the procedure described in Section~\ref{subsec:dmd}, and the spectrum was obtained as described in Section~\ref{subsec:dmdspec}. In the SVD low-rank approximation, $r=19$ components, accounting for about 98\% of the total in terms of the cumulative contribution ratio of the squared singular values (Section~\ref{subsec:dmd}), were retained; this satisfies $r\ge2P$ for the four peaks discussed below. The DMD modes were summed and fitted to $\mu(t)$ by least squares. This time series is compared with the original $\mu(t)$ in Fig.~\ref{fig:ethylene_fit}. Apart from the first transient immediately after the kick, whose peak is underestimated by $\mu_{\mathrm{DMD}}(t)$, the two agree well, showing that the sustained oscillations that determine the spectrum are reproduced by the linear combination of the retained DMD modes.

\begin{figure}[tb]
\centering
\includegraphics[width=0.85\linewidth]{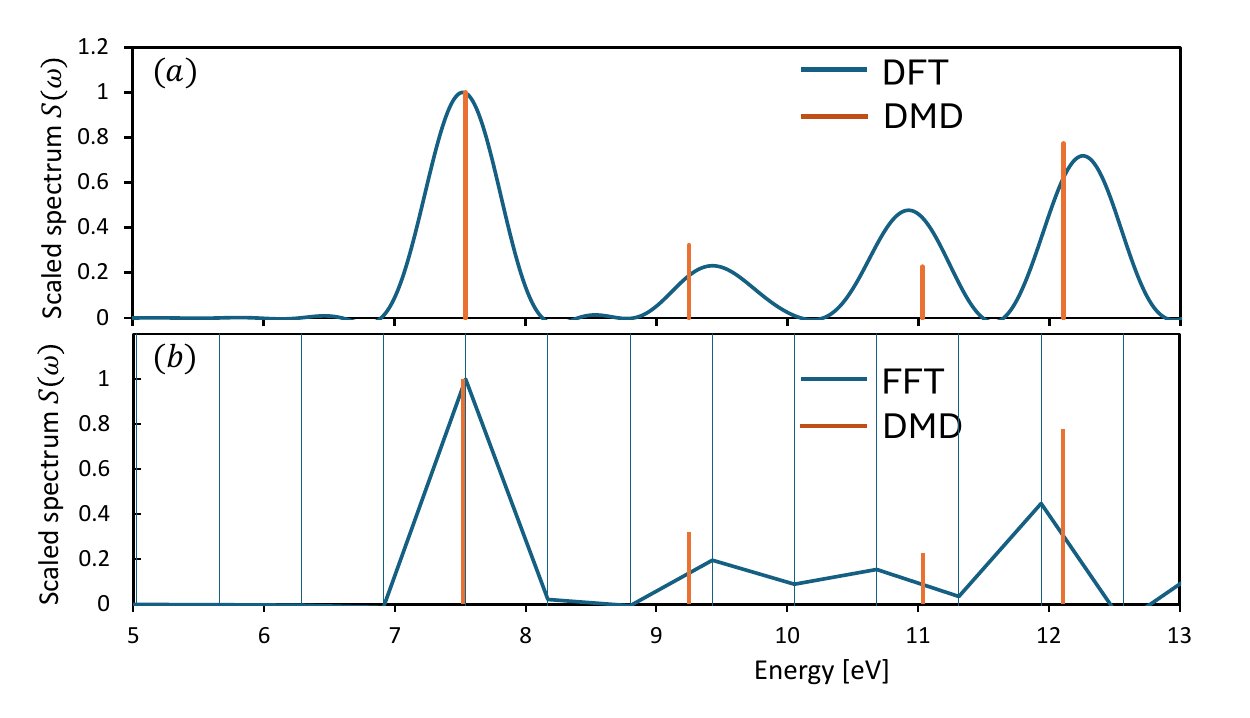}
\caption{Comparison of the total oscillator strength $S(\omega)$ obtained from the 5000-step dipole moment $\mu(t)$. Blue lines: (a) discrete FT evaluated on a fine frequency grid (labeled ``DFT'' in the panel) and (b) FFT without zero padding, whose values exist only on the grid $2\pi m/T$ (vertical lines). Orange sticks: DMD. Each spectrum is normalized by its largest peak near 7.5~eV.}
\label{fig:ethylene_spectra}
\end{figure}

Figure~\ref{fig:ethylene_spectra} compares the total oscillator strength $S(\omega)$ obtained by FT and DMD from the same $N=5000$ data. To make the role of the FT frequency grid discussed in Section~\ref{subsec:ft} explicit, the discrete FT and the FFT are shown in Figs.~\ref{fig:ethylene_spectra}(a) and (b), respectively. The discrete FT gives broad peaks around 7.5, 9.43, 10.9, and 12.25~eV. For these isolated peaks, the positions can thus be read approximately even from the 5000-step FT; what the short data lack is the resolving power for closely spaced peaks and narrow linewidths. In addition, several weak features appear beside the strong peaks, which are attributed to side lobes arising from the finite observation window. With the FFT, the values exist only on the grid points, and the peaks appear at the grid points 7.54, 9.42, 10.68, and 11.94~eV. This restriction is the discreteness of the frequency grid (the picket-fence effect), which is distinct from spectral leakage; it is not intrinsic to FT and is removed by zero padding or by evaluating the discrete FT on a fine grid as in Fig.~\ref{fig:ethylene_spectra}(a). We therefore use the discrete FT, not the FFT, as the basis for comparison. The DMD sticks are located at 7.54, 9.25, 11.03, and 12.11~eV, within 0.2~eV of the maxima of the discrete FT, i.e., well within the FT linewidth ($2\pi/T\approx0.63$~eV), and without side lobes. The DMD band-edge value, 7.54~eV, differs by 0.03~eV from the 20000-step FT reference, 7.51~eV, which is smaller than the frequency spacing of the reference FT itself (0.157~eV).

\subsection{Benzene, naphthalene, anthracene, and tetracene}\label{subsec:acenes}

DMD was applied to the RT-TDDFT results for benzene, naphthalene, anthracene, and tetracene, in which benzene rings are successively fused one by one. For the four molecules, spectra were obtained by DMD from 5000-step data and compared with those obtained by FT from 20000-step data. All these calculations were also performed with $\Delta t=0.002~\hbar/\mathrm{eV}$.

\begin{figure}[tb]
\centering
\includegraphics[width=0.85\linewidth]{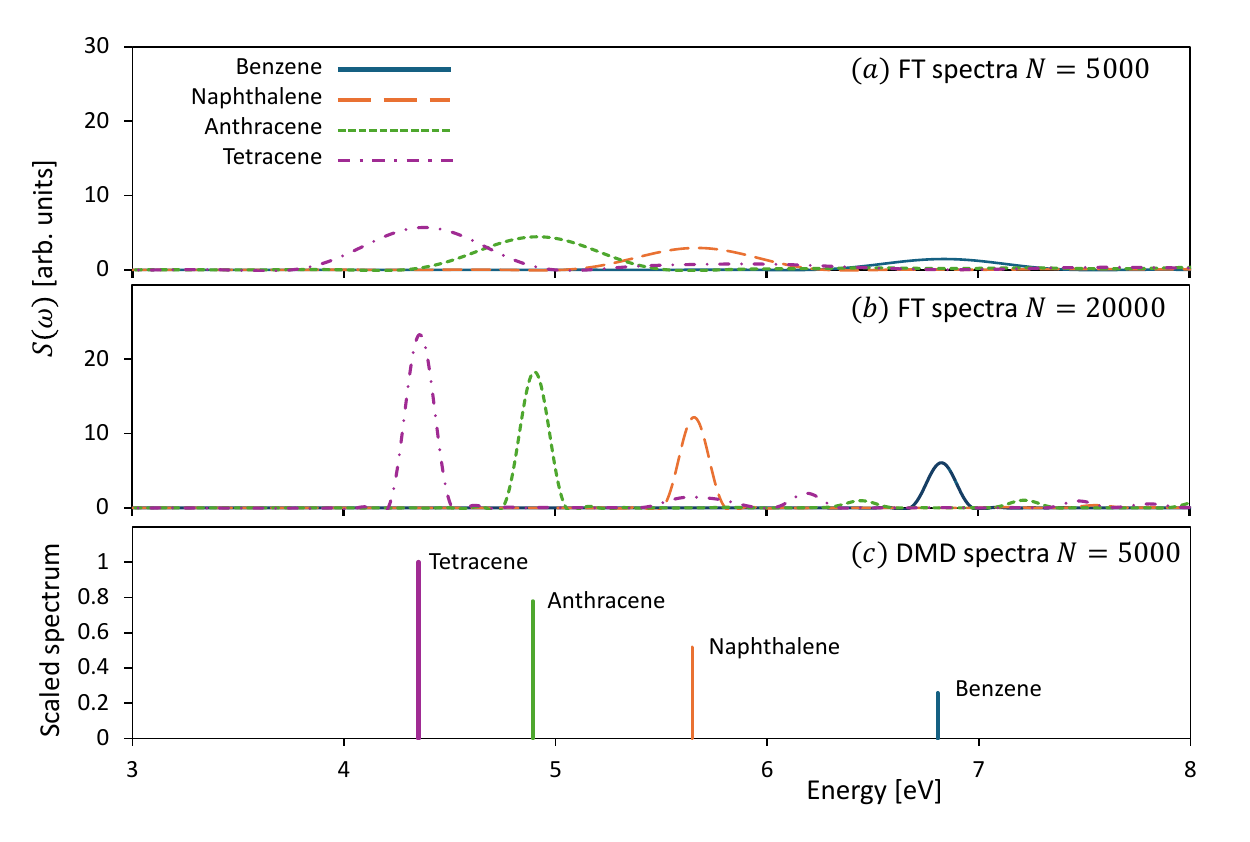}
\caption{Comparison of the oscillator strength $S(\omega)$ for the four small molecules. Obtained by FT from the time evolution of (a) 5000 steps and (b) 20000 steps; (c) obtained by DMD from the time evolution of 5000 steps, normalized by the largest stick (tetracene). The FT spectra in (a) and (b) are not normalized.}
\label{fig:acenes}
\end{figure}

Figure~\ref{fig:acenes} shows the spectra obtained by FT and DMD from RT-TDDFT time evolutions of 5000 and 20000 steps. We focus on the band edge for comparison. As shown in Fig.~\ref{fig:acenes}(a), applying FT to the 5000-step data yields broad band-edge peaks; their approximate positions can be read, but the linewidths are large and weaker features near the band edge are not resolved. The spectra obtained when the time evolution is extended to 20000 steps are shown in Fig.~\ref{fig:acenes}(b). The band-edge peak shifts to lower energy and its intensity increases as the number of fused benzene rings increases. On the other hand, Fig.~\ref{fig:acenes}(c) shows the spectra obtained by DMD using only the 5000-step data. For all four molecules, DMD reproduces the band-edge peaks of the 20000-step FT within 0.03~eV, well below the frequency spacing of the 20000-step FT ($2\pi/T\approx0.157$~eV). Thus one quarter of the propagation time is sufficient to obtain the band-edge peaks. Furthermore, the ordering of the band-edge intensities among the four molecules is also reproduced. In these calculations, the rank was chosen using a cumulative contribution ratio of 90\%, and the oscillator strengths were derived after fitting to the original oscillation by least squares.

\subsection{Fluorene oligomers}\label{subsec:fluorene}

\begin{figure}[tb]
\centering
\includegraphics[width=\linewidth]{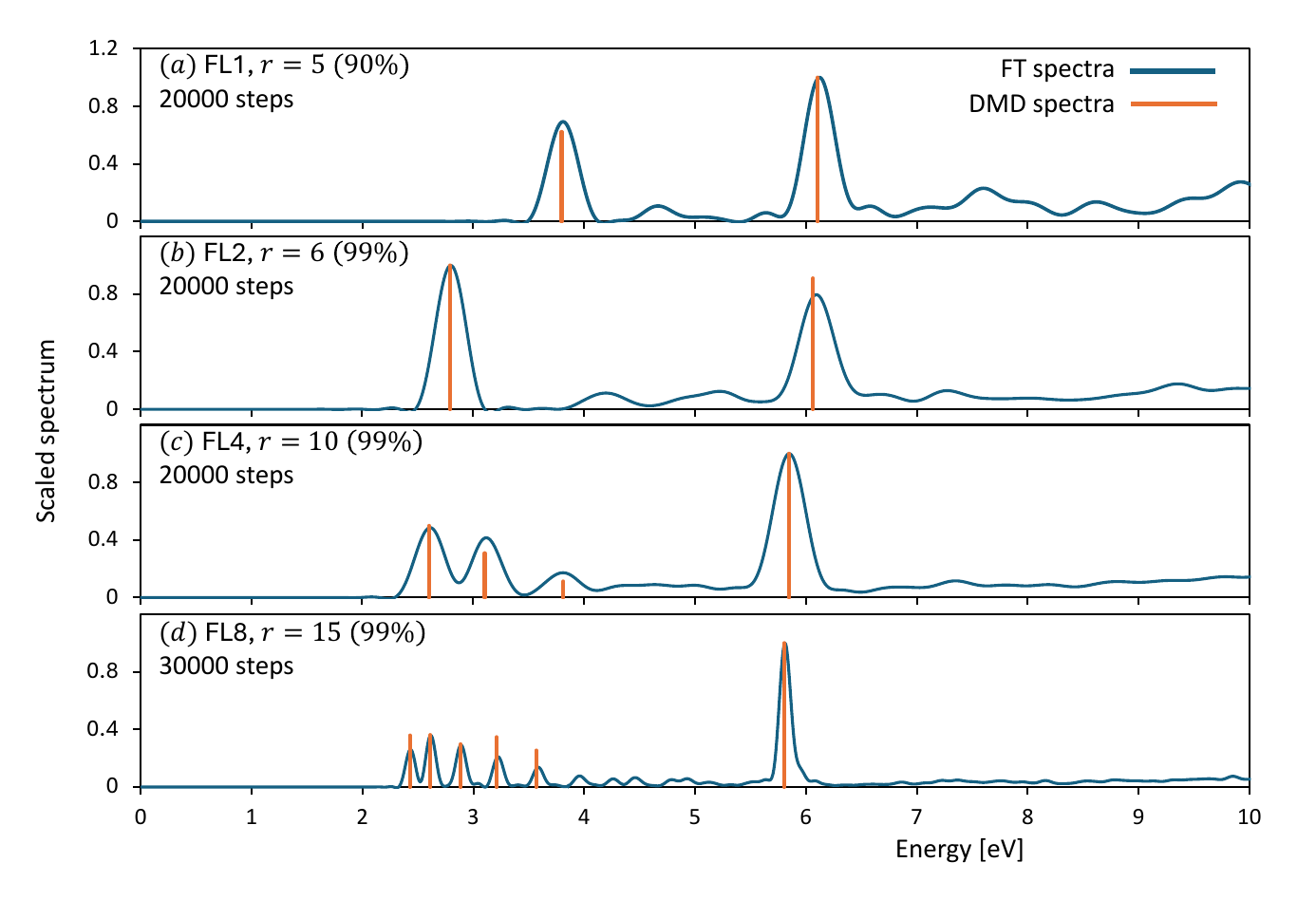}
\caption{Comparison of the oscillator strengths of 9,9-dimethylfluorene (FL) oligomers obtained by FT and DMD from the same time series. Time-series data of 20000 steps were used for (a) the monomer, (b) the dimer, and (c) the tetramer, and 30000 steps for (d) the octamer. In each panel, the FT and DMD spectra are each normalized by their largest peak in the range shown.}
\label{fig:fluorene}
\end{figure}

The same analysis was performed for fluorene oligomers. In the calculations, the alkyl groups at the 9-position of 9,9-dialkylfluorene were replaced by methyl groups, because they contribute little to the low-energy $\pi$--$\pi^{*}$ excitations. Figure~\ref{fig:fluorene} compares the spectra obtained by FT and DMD for the monomer, dimer, tetramer, and octamer. In contrast to Sections~\ref{subsec:ethylene} and \ref{subsec:acenes}, the FT and DMD spectra in Fig.~\ref{fig:fluorene} are obtained from the same time series. Because the band-edge oscillations shift to lower frequencies as the oligomer becomes larger, longer time series were required for the larger oligomers, and the data length was therefore chosen for each oligomer: 20000 steps for the monomer, dimer, and tetramer, and 30000 steps for the octamer ($\Delta t=0.002~\hbar/\mathrm{eV}$). The purpose of this section is thus not to reduce the propagation time, but to examine whether DMD resolves the increasing number of closely spaced band-edge peaks with a small rank. The rank of the DMD low-rank approximation was determined by the cumulative contribution ratio of the squared singular values (Section~\ref{subsec:dmd}). Focusing on the 0--10~eV region, the ranks and cumulative contribution ratios required to identify the main peaks were $r=5\ (90\%),\ 6\ (99\%),\ 10\ (99\%),\ 15\ (99\%)$ for the monomer, dimer, tetramer, and octamer, respectively (Table~\ref{tab:params}).

As the degree of polymerization increases, the structure of the spectra in this energy region changes, and the band edge shifts to lower energy. The band-edge positions obtained by DMD were 3.80, 2.79, 2.60, and 2.43~eV for the monomer, dimer, tetramer, and octamer, respectively. This is attributed to the extension of the $\pi$-conjugation over the oligomer, which reduces the excitation energy. There is also a strong peak around 6~eV, which we tentatively attribute to the benzene rings in the fluorene units. As the degree of polymerization increases, this peak gradually shifts to lower energy.

In the 0--10~eV range, DMD yields two peaks for the monomer and dimer, four for the tetramer, and six for the octamer, including the strong peak near 6~eV. Because each peak requires a pair of conjugate eigenvalues, the rank must be increased accordingly; the ranks used satisfy $r\ge2P$ ($r=5,6,10,15$ for $P=2,2,4,6$). In particular, for the octamer, five of the peaks are closely spaced in the 2--4~eV region, and their positions coincide with those of the peaks of the FT spectrum obtained from the same data. The FT spectra contain additional weak features, which we attribute mainly to side lobes arising from the finite observation window. These features do not appear in the DMD spectrum, because the truncated SVD retains only the dominant oscillations. It should be noted, however, that their absence in the DMD spectrum does not by itself distinguish side lobes from weak but genuine transitions, which may also be discarded by the truncation; their recovery requires a larger rank $r$.

\subsection{DMD modes and the amount of data required for reconstruction}\label{subsec:datasize}

Spectral information at the band edge is directly related to light emission and absorption and is therefore an important indicator in materials design. Based on the DMD analysis described in Section~\ref{sec:methods}, we calculated the DMD mode associated with the band-edge oscillation of ethylene. A DMD mode is essentially a simple oscillation. With $N=5000$ data points, the frequency resolution of FT, $2\pi/T$, is about 0.628~eV, so that the FT peaks are broad (Fig.~\ref{fig:ethylene_spectra}(a)), whereas DMD gave the band-edge peak at 7.54~eV, 0.03~eV from the 20000-step reference. We investigated the effect of further reducing the amount of data.

\begin{figure}[tb]
\centering
\includegraphics[width=\linewidth]{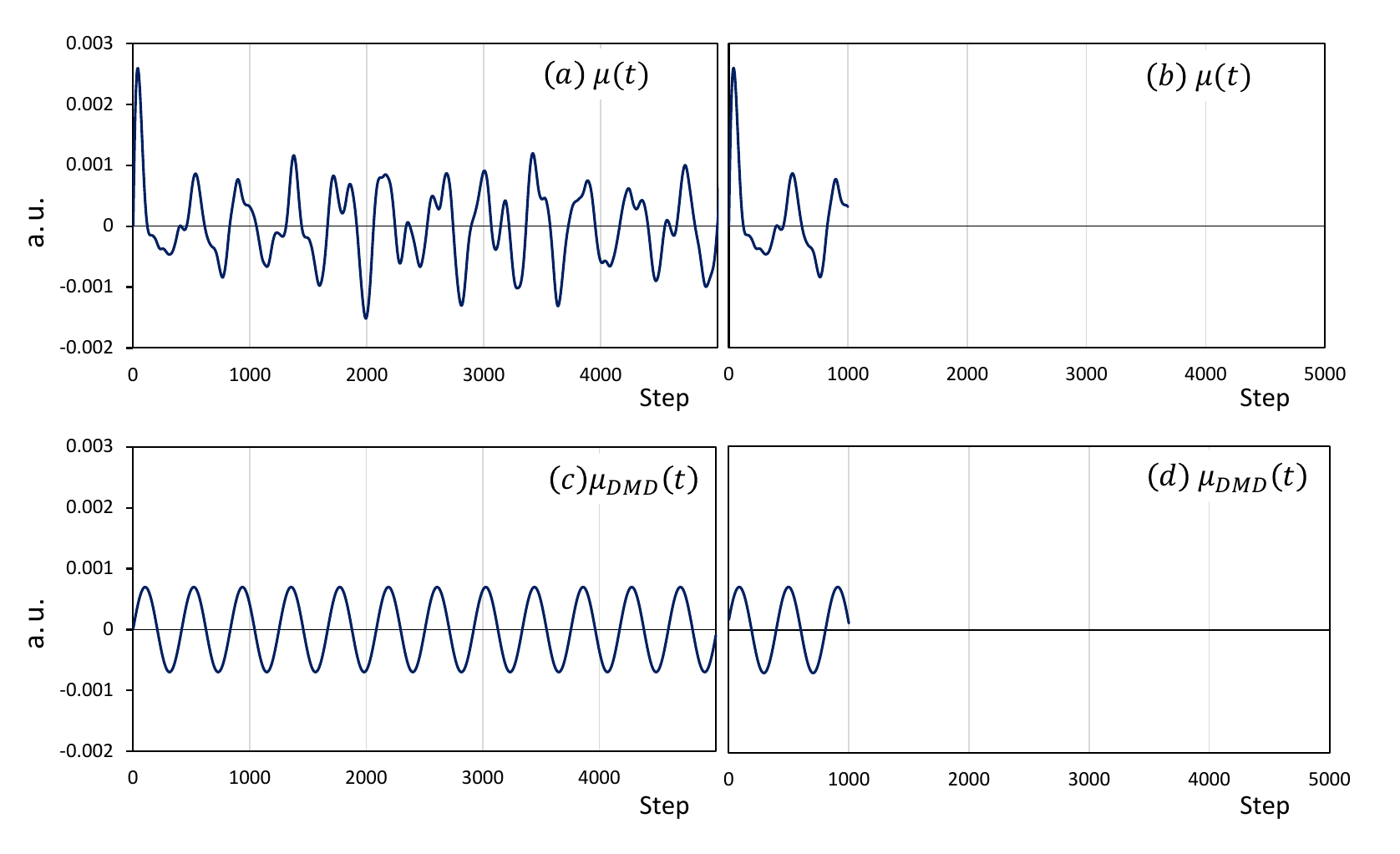}
\caption{DMD modes at the band edge of ethylene ($x$ component). (a) $\mu(t)$ of 5000 steps and (c) the reconstructed band-edge mode $\mu_{\mathrm{DMD}}(t)$; (b) $\mu(t)$ of 1000 steps and (d) the reconstructed band-edge mode $\mu_{\mathrm{DMD}}(t)$.}
\label{fig:dmd_modes}
\end{figure}

Figure~\ref{fig:dmd_modes} compares the time-series data $\mu(t)$ and the band-edge DMD mode $\mu_{\mathrm{DMD}}(t)$ obtained from it for $N=5000$ (Figs.~\ref{fig:dmd_modes}(a,c)) and $N=1000$ (Figs.~\ref{fig:dmd_modes}(b,d)). For $N=5000$, a simple oscillation of about 12 periods is observed, and the peak position is 7.54~eV, as shown in Section~\ref{subsec:ethylene}. For $N=1000$ ($T=2~\hbar/\mathrm{eV}$), the band-edge DMD mode is still observed as a simple oscillation, although only about two periods are covered. The peak position is 7.63~eV, slightly shifted to higher energy; the deviation is 0.09~eV (1.2\%) from the 5000-step DMD value and 0.12~eV (1.6\%) from the 20000-step FT reference, 7.51~eV. A systematic study of the dependence on $N$, $\tau$, and $r$ is left for future work.

\subsection{Estimate of the computational cost}\label{subsec:cost}

Finally, we estimate the computational cost of RT-TDDFT when DMD is used. The estimate below is based on operation counts; the computation times were not measured. As mentioned above, RT-TDDFT consists of computing the time evolution of the dipole moment by first-principles calculations and performing spectral analysis based on it. The former repeats, at every time step, a first-principles calculation whose cost in our implementation scales as the cube of the number of atoms $M$. At every step, the orthogonalization of the orbitals and the evaluation of the Hartree potential are required. As $M$ increases, both the number of occupied orbitals and the number of grid points grow in proportion to $M$, because the simulation box must be enlarged to contain the molecule; the orthogonalization, whose cost is proportional to the square of the number of orbitals times the number of grid points, therefore scales as $O(M^{3})$. The computational cost is therefore $O(M^{3}N)$, which dominates the total RT-TDDFT computation time.

The latter, spectral analysis, transforms the precomputed data at once. The discrete FT evaluated at $N_{\omega}$ frequencies costs $O(NN_{\omega})$, i.e., $O(N^{2})$ for $N_{\omega}\sim N$, and the FFT costs $O(N\log N)$. Because DMD includes the SVD of the trajectory matrix, of size $\tau\times(n-1)$ with $\tau=N/2$, its cost is $O(N^{3})$, larger than that of FT. For $N=5000$ the matrix is of order 2500, whereas for the fluorene octamer ($N=30000$) it is of order 15000, for which the cost of the SVD is no longer negligible and a smaller $\tau$ or a truncated SVD algorithm may be preferable.

For ethylene and the four acenes, DMD on 5000 steps reproduced the band-edge peak positions obtained by FT from 20000 steps. In these cases, the number of propagation steps, and hence the dominant part of the cost, is reduced by a factor of four. For the fluorene oligomers, the present results do not show such a reduction, because the FT and DMD were applied to the same data.

\section{Concluding remarks}\label{sec:conclusion}

RT-TDDFT is an excellent computational method for obtaining excited states and optical spectra of molecules. Spectra are generally obtained by FT, whose resolving power is limited by the propagation time $T$; with short data, the peaks are broad and closely spaced peaks are not separated. Focusing on the fact that the dynamic dipole moment is time-series data containing multiple frequency components, we performed oscillation analysis using DMD of a delay-embedded trajectory matrix, extending our previous short report~\cite{tani2025jccj}.

The main advantage of DMD is that the excitation energies are obtained as continuous parameters, not restricted to the FT frequency grid $2\pi/T$; their accuracy, however, still depends on the data length $N$, the window length $\tau$, and the rank $r$ (or the cumulative contribution ratio), which must be chosen appropriately, as well as on the noise. Truncated SVD retains only the dominant components of the trajectory matrix, and the amplitudes of the resulting (generally non-orthogonal) DMD modes are determined by least-squares fitting to the original dipole moment. For ethylene and four acenes, DMD on 5000-step trajectories reproduced the band-edge peak positions of 20000-step FT spectra within 0.03~eV, smaller than the 0.157~eV grid spacing of the reference, together with the ordering of the band-edge intensities among the acenes; for ethylene, the band-edge peak was obtained within 0.12~eV of the reference even from 1000 steps. For isolated peaks, the FT of the same short data also gives the approximate positions, and the grid restriction of the FFT is removed by zero padding; the gain of DMD lies in the sharp, side-lobe-free assignment of individual modes. For fluorene oligomers up to the octamer, DMD with a small rank resolved the closely spaced band-edge peaks at the positions of the FT peaks obtained from the same data.

For the systems in which 5000 steps suffice, the number of propagation steps is reduced by a factor of four. In this work, $r$ was chosen by cumulative contribution ratios of 90--99\%, depending on the system. The sensitivity of the results to $r$ and $\tau$ and the possible loss of weak transitions by the truncation remain to be examined systematically, as does the application of short-time DMD to larger systems such as the fluorene oligomers.

\section*{CRediT authorship contribution statement}

All authors contributed equally to this work. Naoki Tani, Satoru S. Kano, and Yasunari Zempo shared the calculations and the analysis, and checked each other's results.

\section*{Declaration of competing interest}

The authors declare that they have no known competing financial interests or personal relationships that could have appeared to influence the work reported in this paper.

\section*{Acknowledgements}

This work was supported by the Takahashi Industrial and Economic Research Foundation.

\section*{Declaration of generative AI and AI-assisted technologies in the writing process}

During the preparation of this work the authors used Claude Code (Anthropic) in order to review the manuscript, revise the English text, and convert the manuscript to the journal template. After using this tool, the authors reviewed and edited the content as needed and take full responsibility for the content of the published article.

\bibliographystyle{elsarticle-num}
\bibliography{references_v2}

\end{document}